\documentclass[aps,preprint,preprintnumbers,amsmath,amssymb]{revtex4}
\usepackage{amsmath,mathrsfs,amsbsy,color,graphicx,bm,amsthm,amsfonts}
\usepackage{units}
\usepackage{natbib}
\usepackage{bbm}
\usepackage{graphicx}
\usepackage{times}
\usepackage{dcolumn}
\usepackage{mathrsfs}
\usepackage{amsmath,amssymb,epsfig}
\usepackage{epstopdf}
\usepackage{hyperref}

\begin{document}

\title{ Satellite-based quantum steering with continuous-variables}

\author{Qianqian Liu$^{1}$\footnote{Email: qianqianliu@xtu.edu.cn}, Shu-Min Wu$^{2}$\footnote{Email: smwu@lnnu.edu.cn}, Cuihong Wen$^{3}$, and Jieci Wang$^{3}$\footnote{Email: jcwang@hunnu.edu.cn (corresponding author)}}
\affiliation{$^1$  Department of Physics, Xiangtan University, Xiangtan 411105, Hunan Province, China }
\affiliation{$^2$  Department of Physics, Liaoning Normal University, Dalian 116029, China }
 \affiliation{$^3$  Department of Physics, Key Laboratory of Low Dimensional Quantum Structures and Quantum Control of Ministry of Education,
 Hunan Normal University, Changsha 410081, China}

\begin{abstract}
The Gaussian quantum steering in free space is a key resource for satellite-based quantum communication.
In this work, we model the free space transmission of Gaussian states as a fading and noisy quantum channel, incorporating key loss mechanisms including diffraction, atmospheric attenuation, turbulence, and receiver-side background photons.
Our study encompasses a broad range of practical conditions,
including uplink and downlink transmission, daytime and nighttime operation.
We show that Gaussian steerability decreases monotonically with satellite altitude, transitioning from two-way to one-way steering and ultimately to non-steerability.
Furthermore, we find that the nighttime downlink channel experiences the lowest overall loss and exhibits the greatest robustness, thereby providing the most favorable conditions for achieving Gaussian quantum steerability.
Our results quantitatively characterize channel-induced steering asymmetry and provide guidelines for optimizing continuous-variable satellite quantum communication.

\end{abstract}
\vspace*{0.5cm}

\maketitle
\section{Introduction}\label{section1} 

The realization of long distance quantum communication is a fundamental milestone toward the development of global quantum networks \cite{2016Quantum2,2022Quantum2,2017Satellite2}. In recent years, substantial effort has focused on studying quantum correlations and quantum key distribution between ground based stations and low Earth orbit satellites, which form essential links for interconnecting terrestrial quantum networks on a global scale \cite{2019Satellite,2020Satellite,2024Satellite,wu2025Gaussian}.
Quantum steering, a distinct form of quantum correlation, characterizes the ability of local measurements performed on one subsystem to remotely influence the conditional states of another spatially separated subsystem \cite{PhysRev.47.777,2007Steering,2014Quantification}. It occupies an intermediate position in the hierarchy of quantum correlations, lying between entanglement and Bell nonlocality. Operationally, steering asks whether one party can demonstrate that the other party’s conditional states, inferred from measurement outcomes, cannot be explained by any local hidden-state model. In this sense, steering captures an intrinsically directional form of quantum correlation.
The directional characteristics of
quantum steering are of vital importance for applications ranging from quantum random number generation to secure information transfer across quantum networks
\cite{bao1,random,PRL170405}.
A notable feature of quantum steering is its intrinsic asymmetry---Alice may be able to steer Bob, while the converse does not necessarily hold. 
Steerability in a given direction constitutes the operational resource for one-sided device-independent quantum key distribution, as it enables information-theoretic security even when one party’s device is untrusted \cite{2015Gaussian,2024Gaussian,0Observation,2017Manipulating,PhysRevLett.119.160501,2024Phase,Huang:2025gme}.  

On the other hand, free space quantum channels are inherently lossy and noisy. The impact of atmospheric turbulence on classical optical signals has been extensively characterized \cite{Fante1975Electromagnetic,Fante1980Electromagnetic},
and recent studies have extended such investigations to quantum atmospheric  channels, demonstrating that the nonclassical properties of quantum states can be preserved under realistic conditions \cite{2016Vasylyev,2012Toward}.
In such channels, optical signals propagating through the atmosphere are significantly affected by diffraction, atmospheric extinction, turbulence-induced fluctuations. In addition, the received signal is inevitably contaminated by environmental background photons collected at the detection stage. These effects collectively give rise to fading and noisy quantum channels, where the transmittance varies randomly due to deterministic attenuation and random perturbations 
\cite{2021Limits,2023Continuous3,2012Toward,2024Satellite}. 
Given these accurate channel models, a detailed assessment of quantum state propagation across different operational conditions
(uplink/downlink and daytime/nighttime operation) is vital for understanding how such environments modify the symmetry properties of Gaussian quantum steering. This evaluation is key to determining the feasibility and enhancing the performance of satellite-based quantum communication systems. 

In this study, we assume that the ground and satellite observers initially share a two-mode squeezed vacuum state for implementing the quantum steering protocol. During free space propagation, the optical field at wavelength $\lambda$ = 800 $\text{nm}$ undergoes diffraction and atmospheric attenuation, while receiver-side background noise further degrades the received signal quality. 
In addition, atmospheric turbulence gives rise to beam wandering and beam broadening. Collectively, these effects result in an instantaneous lossy fading and noisy channel between the ground station and the satellite. 
 Using the covariance matrix formalism for Gaussian states, we evaluate the steerability under both uplink and downlink configurations. 
 The results show the Gaussian steerability consistently decreases with increasing
satellite altitude, transitioning from two-way to one-way steering, and eventually vanishing. Moreover, we find that nighttime downlink operation offers the most favorable conditions for maintaining free space Gaussian quantum steerability.
By examining the influence of squeezing parameters and receiver configurations on Gaussian quantum steering, we gain deeper insight into how to mitigate the loss mechanisms of optical signals during propagation in free space.

 This paper is structured as follows. Sec. II details the free space propagation of optical signals between
the ground station and the satellite, with an emphasis on incorporating the various error sources that influence signal transmission.
  Sec. III provides a brief introduction to the definition and quantification of Gaussian steering.
In Sec. IV, we investigate the distribution characteristics of Gaussian steerability in free space optical communication systems.
Finally, the conclusions are drawn in Sec. V.

\section{THEORETICAL FRAMEWORK}\label{section2}

\begin{figure}[htbp]
\centering
\includegraphics[width=0.45\textwidth]{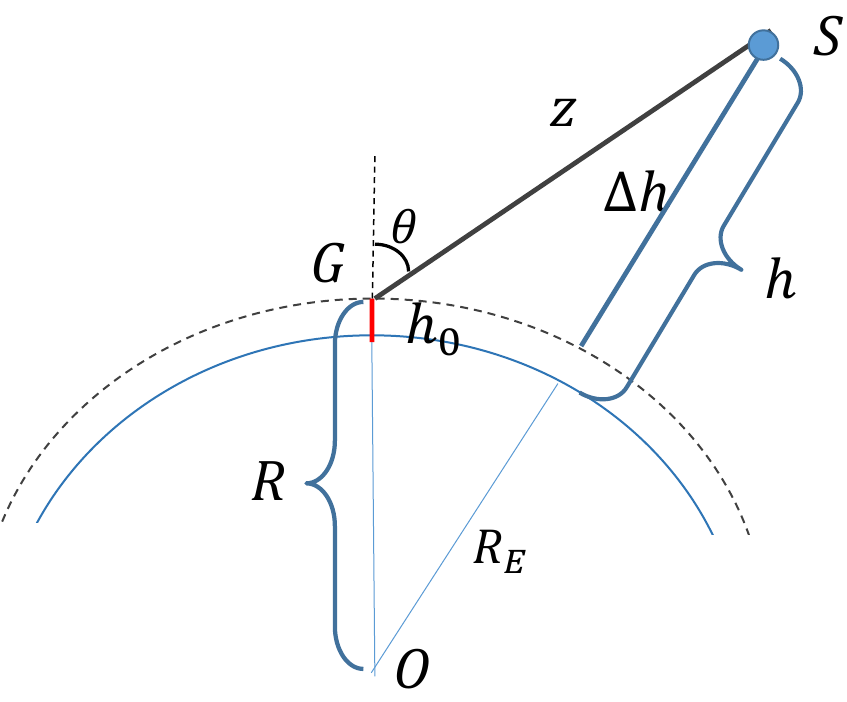}
\caption{ Basic geometry for satellite communications. A satellite (S) at altitude 
$h$ is observed from a ground station (G) at zenith angle $\theta$, corresponding to a slant propagation distance $z$. 
}
\label{figure1}
\end{figure}

In this study, we consider communication between a ground station at height $h_{0}$ and a satellite in orbit at a radius $R_{0}=h+R_{E}$, where the satellite's height relative to Earth's surface is given by $h$, with $R_{E}$ representing the Earth's radius (see Fig. \ref{figure1}). When observed from the ground station at zenith angle $\theta$,
the effective altitude of the satellite is denoted by \cite{2019Satellite,2020Satellite}
\begin{equation}\label{distance1}
 z=\sqrt{(\Delta h)^{2}+2\Delta hR+R^{2}\text{cos}^{2}\theta}-R\text{cos}\theta,
\end{equation}
where
\begin{equation}\label{distance2}
 \Delta h=h-h_{0}=\sqrt{R^{2}+z^{2}+2zR\text{cos}\theta}-R,\ \
 R=R_{E}+h_{0},
\end{equation}
and we specifically focus on the case of zenith communication, corresponding to
$\theta=0$. Hereafter, the ground station is assumed to be located at sea level ($h_{0}=0$).

We examine the propagation of optical signals from the ground station to the satellite through free space, considering the various environmental factors that affect this transmission. 
Each of these physical processes is modeled as an independent attenuation channel, characterized by a transmittance parameter $\tau_{i}$. The effect of each channel is described using a beamsplitter model \cite{2004Minimum,2007Entanglement,2014Quantum,2022Gravity}. The optical mode $\hat{a}$ can be decomposed into the signal mode $\hat{a}$ and a thermal mode $\hat{a}_{th}$
\begin{equation}
\begin{aligned}\label{transmit1}
\hat{a} &\longrightarrow \sqrt{\tau_i} \hat{a} + \sqrt{1 - \tau_i} \hat{a}_{\text{th}}, \\
\hat{a}_{\text{th}} &\longrightarrow \sqrt{\tau_i} \hat{a}_{\text{th}} - \sqrt{1 - \tau_i} \hat{a}.
\end{aligned}
\end{equation}
The propagation of optical signals in free space is a combined effect of different loss mechanisms, 
and the total loss rate is $\tau=\prod_{i=1}^{N} \tau_{i}$ \cite{2019Satellite,2021Limits,2020Satellite,2024Satellite}.

\subsection{Diffraction}\label{section21}

In this subsection, we analyze the influence of diffraction on the free space propagation of optical signals. The optical field is modeled as a quasimonochromatic bosonic mode, represented by a Gaussian beam with wavelength $\lambda$, initial waist $\omega_{0}$ and wavefront curvature radius $R_{0}$. 
In the collimated case, the curvature radius is taken as $R_{0}\rightarrow \infty$.
The beam is prepared by the transmitter (whose aperture is sufficiently larger than $\omega_{0}$) and directed toward the receiver, whose aperture is circular with radius $a_{R}$. The Rayleigh range is given by $z_{R}=\pi\omega^{2}_{0}/\lambda$.
The far-field condition is satisfied when the transmission distance $z$
fulfills $z\gg z_{R}$.

During propagation, the beam radius evolves as
\begin{equation}\label{diffract-waist}
\omega^{2}_{z}=\omega^{2}_{0}\left[1+(\frac{z}{z_{R}})^{2}\right],
\end{equation}
which explicitly quantifies the diffraction-induced spreading of the Gaussian mode as a function of propagation distance.
The transmissivity induced by diffraction is given by \cite{Svelto2010Principles}
\begin{equation}\label{diffract}
\tau_{\text{diff}}=1-e^{-2(a_{R}/\omega_{z})^{2}}.
\end{equation}

\subsection{Atmospheric attenuation}\label{section22}

The transmissivity of an optical signal affected by atmospheric attenuation at a fixed altitude is denoted as
\cite{2024Satellite,2020Satellite}
\begin{equation}\label{atm}
\tau_{\text{atm}}=\text{exp}\left[-\alpha_{0}ze^{-h/\tilde{h}}\right].
\end{equation}
The attenuation is quantified through the extinction coefficient
 $\alpha_{0}=N_{0}\sigma$, where $N_{0}$ represents the particles density, and $\sigma=\sigma_{\text{abs}}+\sigma_{\text{sca}}$ is the total cross section, accounting for both absorption and scattering processes. A typical atmospheric scale height is taken as $\tilde{h}$=6600 m \cite{2019Satellite}.
At sea level, for a Gaussian beam with a wavelength of $\lambda$ = 800 nm, the extinction factor is estimated as $\alpha_{0}=5\times10^{-6}\text{m}^{-1}$.
When the satellite altitude is treated as a variable, the corresponding transmissivity of the optical link from the ground to the satellite, under the influence of atmospheric attenuation, is denoted by
\begin{equation}
\tau_{\mathrm{atm}}=e^{-\alpha_{0} \int_{0}^{z(h, \theta)} \mathrm{d} y e^{-h(y, \theta) / \tilde{h}}}.
\end{equation}

\subsection{Detector efficiency and thermal background}\label{section23}

In atmospheric free space optical communication, the efficiency of the detector plays a significant role in the overall transmissivity of the channel.
An ideal detector has efficiency 
$\tau_{\mathrm{eff}}=1$, while for a non-ideal detector $\tau_{\mathrm{eff}}<1$.
In addition to detecting signal photons, the detector also captures thermal radiation from the atmosphere, modeled by the thermal mode operator $\hat{a}_{th}$. The average number of thermal photons detected is given by
$\tau_{\mathrm{eff}}n$, where $n$ represents the mean number of thermal photons from the background environment. We assume that the number of effective thermal photons that the signal path receives corresponds to the number of thermal photons the detector can capture. For quantitative analysis, we define the parameters \cite{2020Satellite}
\begin{equation}
\begin{aligned}
\Gamma_R &= \Delta\lambda\Delta t\Omega_{\text{fov}} a_R^2, \\
N_{BB} &= 2c\lambda^{-4} \left[ e^{h_{p}c/(\lambda k_B T)} - 1 \right]^{-1}, \\
n &= \Gamma_R N_{BB},
\end{aligned}
\end{equation}
where $\Gamma_R$ is the photon collection efficiency,
 $\Delta t$ and $\Delta\lambda$ are the detection time and spectral filter, respectively,
$a_{R}$ and $\Omega_{\text{fov}}$ are the aperture
radius and the field of view of the receiver,
and $N_{BB}$ represents the thermal photon number derived from the black-body radiation formula, expressed in units of
$\Gamma^{-1}_R$. 
In addition, $c$ represents the speed of light, 
$h_{p}$ is Planck’s constant, $\kappa_{B}$ denotes Boltzmann’s constant, 
$T$ is the temperature, and $n$ is the mean thermal photon number. 

We take $\Delta t$=10 ns and $\Delta \lambda$ =1 nm for the detector, and $\Omega_{\text{fov}}=10^{-10}$ sr and  $a_R$ = 40 cm for the receiving telescope \cite{2020Satellite}.
Under these conditions, the mean thermal photon number is calculated for both downlink and uplink configurations. For the downlink channel, the average thermal photon number is $n^{\mathrm{down}}_{\mathrm{day}}=0.30$ during daytime and $n^{\mathrm{down}}_{\mathrm{night}}=3.40 \times 10^{-6}$ at night. For the uplink channel, the corresponding values are $n^{\mathrm{up}}_{\mathrm{day}}=0.22$ and $n^{\mathrm{up}}_{\mathrm{night}}=5.43 \times 10^{-7}$ \cite{2020Satellite,05Background,09Feasibility}.

\subsection{Turbulence}\label{section24}
In this section, we examine the impact of weak atmospheric turbulence on the propagation of optical signals in free space, which is typically representative of high elevation angle satellite links, and in this work we focus on the zenith communication configuration. 
Under weak turbulence, the received beam profile is jointly determined by diffraction and turbulence induced fluctuations over different spatial scales \cite{Fante1975Electromagnetic,Fante1980Electromagnetic}. The short-term beam width characterizes the instantaneous beam spot including diffraction and turbulence induced spreading, while the long-term beam width additionally incorporates centroid fluctuations associated with beam wandering. In this sense, the long-term beam profile should be understood as the net statistical result of diffraction together with the combined effects of small-scale and large-scale turbulent eddies. Correspondingly, the beam centroid exhibits random displacement around the receiver center, which can be quantified by a beam-wandering variance
$\sigma_{\text{TB}}^2$. 
Additional pointing errors contribute a variance
$\sigma_{\mathrm{P}}^2 \simeq (10^{-6} z)^2$, yielding a total centroid variance
$\sigma^{2}=\sigma_{\mathrm{TB}}^{2}+\sigma_{\mathrm{P}}^{2}$.

We explicitly derive the parameters $\omega_{\text{st}}$ and $\sigma_{\text{TB}}^2$ based on turbulence models suitable for satellite communications. The propagation channel can be characterized by the spherical wave coherence radius, which for the uplink configuration is given by \cite{Fante1975Electromagnetic,Fante1980Electromagnetic}
\begin{equation}\label{D1}
\begin{aligned}
\rho_{0}  &=\left[1.46 k^{2} \int_{0}^{z} \mathrm{~d} \xi\left(1-\frac{\xi}{z}\right)^\frac{5}{3}C_{n}^{2}(h(\xi, \theta))\right]^\frac{-3}{5}.
\end{aligned}
\end{equation}
For the downlink configuration, the corresponding expression is obtained by replacing the propagation variable according to $\xi \rightarrow z - \xi$.
For a beam with wavenumber $k = 2\pi/{\lambda}$ propagating over a distance $z$, the spherical wave coherence radius is expressed as
\begin{equation}\label{D2}
\begin{aligned}
\rho_{0}  &=(0.548k^{2}C_{n}^{2}z)^{-3/5},
\end{aligned}
\end{equation}
where $C_{n}^{2}$ is the refractive index structure parameter, which measures the strength of fluctuations in the refractive index induced by spatial variations of temperature and pressure, and is typically modeled using the Hufnagel-Valley turbulence model
\cite{1964Modulation,Valley1980Isoplanatic}
\begin{equation}\label{Cn}
C_n^2 = 5.94 \times 10^{-53} \left( \frac{v}{27} \right)^2 h^{10} e^{-h/1000} + 2.7 \times 10^{-16} e^{-h/1500} + A e^{-h/100}.
\end{equation}
We take the wind speed $v$ =21 m/s, and $A_{\text{day(nignt)}}=2.75(1.7)\times10^{-14}\text{m}^{-2/3}$ for daytime (nighttime).
In this regime, the long term beam waist can be approximated by
\cite{2024Satellite}
\begin{equation}\label{lt}
\omega_{\mathrm{lt}}^{2} \simeq \omega_{z}^{2}+2\left(\frac{\lambda z}{\pi \rho_{0}}\right)^{2}.
\end{equation}
 
Beam broadening is caused by the interaction of the beam with vortices smaller than the beam waist and acts on a fast time scale, which will replace the beam waist of the Gaussian beam from $\tau_{\text{z}}$ to $\tau_{\text{st}}$
\begin{equation}\label{st}
\tau_{\text{st}}=1-e^{-2(a_{R}/\omega_{st})^{2}}.
\end{equation}
Here, we can write
\begin{equation}\label{st1}
\omega_{\mathrm{st}}^{2} \simeq \omega_{z}^{2}+2\left(\frac{\lambda z}{\pi \rho_{0}}\right)^{2}(1-\phi)^{2},\ \quad \phi = 0.33(\rho_0 / \omega_0)^{1/3},
\end{equation}
where $\omega_0$ plays the role of the effective transverse scale of the transmitted Gaussian beam.
In the weak turbulence regime, where $\phi\ll1$, we can approximate
$(1 - \phi)^2 \approx 1 - 0.66(\rho_0 / \omega_0)^{1/3}$ \cite{2021Limits,2023Continuous3,1973Short}.
The large scale turbulence variance is related to the corresponding short-term turbulence parameters through
\begin{equation}\label{TB}
\sigma_{\text{TB}}^2 = \omega_{\text{lt}}^2 - \omega_{\text{st}}^2 \approx \frac{0.1337 \lambda^2 z^2}{\omega_0^{1/3} \rho_0^{5/3}}.
\end{equation}
When the communication system operates within the near-zenith angle and with moderately sized receiver apertures, the impact of atmospheric turbulence on the downlink process can be neglected \cite{2020Satellite}. 
In this regime, the atmospheric path is shortest, and the receiver aperture captures most of the optical beam. 
Therefore, the long-term beam width can be accurately approximated as $w_{\rm lt} \simeq w_{\rm st} \simeq w_z$, with $\sigma_{\rm TB}^2$ effectively set to zero.

We consider the parameter $q$ 
as the instantaneous displacement between the beam centroid and its original center, also known as deflection.
The Gaussian random walk around the receiver center induces a Weibull distribution for the deflection $q$, which is expressed by a zero-mean density function 
\begin{equation}
    P_{\text{WB}}(q) = \frac{q}{\sigma^2} e^{-\frac{q^2}{2\sigma^2}}.
\end{equation}
For each instantaneous deflection $q$, the corresponding transmissivity $\tau(q)\leq \tau_{\text{max}}$ happens with a probability $P(\tau)$.  
Each realization of $q$ therefore corresponds to a total transmissivity
\begin{equation}
\tau(q)=\tau_{\mathrm{st}}(q)\tau_{\mathrm{atm}}\tau_{\mathrm{eff}}.
\end{equation}
The maximum transmissivity is $\tau_{\mathrm{max}}=\tau_{\mathrm{st}}(q=0)\tau_{\mathrm{atm}}\tau_{\mathrm{eff}}$.
The probability distribution over $q$ induces then another probability distribution over $\tau$ \cite{2012Toward,2020Satellite},
\begin{eqnarray}
P(\tau) & = & \frac{q_{0}^{2}}{\gamma \sigma^{2} \tau}\left(\log \frac{\tau_{\max }}{\tau}\right)^{\frac{2}{\gamma}-1} \exp \left[-\frac{q_{0}^{2}}{2 \sigma^{2}}\left(\log \frac{\tau_{\max }}{\tau}\right)^{\frac{2}{\gamma}}\right],
\end{eqnarray}
where we have defined \cite{2024Satellite}
\begin{equation}
\begin{aligned}
q_{0}&  =a_R\left[\log\left(\frac{2\tau_\mathrm{st}}{1-\Lambda_0\left(\tau_\mathrm{st}^\mathrm{far}\right)}\right)\right]^{-1/\gamma},\\
\mathrm{\gamma} & =\frac{4\tau_\mathrm{st}^\mathrm{far}\Lambda_1\left(\tau_\mathrm{st}^\mathrm{far}\right)}{1-\Lambda_0\left(\tau_\mathrm{st}^\mathrm{far}\right)}\left[\log\left(\frac{2\tau_\mathrm{st}}{1-\Lambda_0\left(\tau_\mathrm{st}^\mathrm{far}\right)}\right)\right]^{-1},\\
\tau_{\mathrm{st}}^{\mathrm{far}} & =\frac{2a_R^2}{\omega_\mathrm{st}^2}, 
\quad \Lambda_{n}(x) =e^{-2x}I_n(2x).
\end{aligned}
\end{equation}

\section{Measurement of quantum steerability for continuous-variables}\label{section3}
In this section we quantify Gaussian steering, i.e., steerability under the restriction to Gaussian measurements on the steering party. Therefore, when the Gaussian steering measure vanishes, this indicates the absence of steerability within the Gaussian measurement framework, but does not exclude the possibility that steering could be revealed using non-Gaussian measurements. We consider a quantum steering measurement of the two body Gaussian state $\sigma_{AB}$ of the $(n+m)$ mode system
\cite{2011Gaussian}. The first moment of this state is zero and its covariance matrix is expressed in normalized block form
\begin{equation}\label{CM}
\sigma_{AB} = \begin{pmatrix} A &C \\C & B \end{pmatrix},
\end{equation}
where $A$ represents the $2n\times2n$ covariance submatrix for subsystem Alice, and $B$ is the $2m\times2m$ covariance submatrix for subsystem Bob.
For $\sigma_{AB}$ to describe a physical Gaussian state, its covariance matrix must satisfy the uncertainty relation (the so-called bona fide condition), i.e.,
\begin{equation}\label{st}
\sigma_{AB}+i(\Omega_{A}\oplus\Omega_{B})\geq 0, \quad \Omega_{A}=
\bigoplus_{k=1}^{n_A} J, \quad \Omega_{B}=
\bigoplus_{k=1}^{n_B} J,
\end{equation}
where $J=\begin{pmatrix}0 & 1 \\ -1 & 0\end{pmatrix}$ is the standard single mode symplectic form.
If Alice's measurement $R_{A}$ yields a result $r_{A}$, the conditional state $\rho^{r_{A}|R_{A}}$ is also a Gaussian state, and its covariance matrix remains independent of the specific measurement outcome from Alice.
The existence of Gaussian steering from Alice to Bob is equivalent to the violation of the steering inequality \cite{2007Steering}:
\begin{equation}\label{st11}
\sigma_{AB}+i(0_{A}\oplus\Omega_{B})\geq 0,
\end{equation}
This violation serves as both a necessary and sufficient condition for demonstrating quantum steering from Alice to Bob in the state $\sigma_{AB}$. 
When Bob’s subsystem is single-mode, the steerability measure simplifies to the closed form \cite{2014Quantification}
\begin{equation}\label{st1}
\begin{aligned}
\mathcal{G}^{A \rightarrow B}\left(\sigma_{A B}\right) & =\max \left\{0, \frac{1}{2} \ln \frac{\operatorname{det} A}{\operatorname{det} \sigma_{A B}}\right\}, \\
& =\max \left\{0, \mathcal{S}(A)-\mathcal{S}\left(\sigma_{A B}\right)\right\}.
 \end{aligned}
\end{equation}
For Gaussian states, there is a one to one correspondence between the quantum state 
$\rho$ and its covariance matrix $\sigma$. $\mathcal{S}\left(\rho\right)=\frac{1}{2} \ln \operatorname{det}\sigma$ is the von Neumann entropy of a Gaussian state $\rho$ \cite{2012Measuring}.
Similarly, Gaussian steering in the opposite direction ($B\rightarrow A$) is obtained by swapping the roles of subsystems $A$ and $B$, leading to an expression structurally similar to Eq. (\ref{st1}). 
 This directional dependence highlights the inherent asymmetry of Gaussian quantum steering: while Alice can steer Bob, the converse 
$B\rightarrow A$ is not necessarily possible.

\section{THE INFLUENCE OF SATELLITE QUANTUM COMMUNICATIONS ON QUANTUM STEERABILITY}\label{section4}

The initial state of the modes is prepared by the two-mode squeezed vacuum state with squeezing parameter $s$, which is described by the covariance matrix
\cite{2007Continuous}
\begin{equation}\label{CM1}
\sigma_{AB} = \begin{pmatrix} \text{cosh}(2s)I_{2} &\text{sinh}(2s)\sigma_{z} \\ \text{sinh}(2s)\sigma_{z} & \text{cosh}(2s)I_{2} \end{pmatrix},
\end{equation}
where
$I_{2}=\text{diag(1,1)}$, $\sigma_{z}=\text{diag(1,-1)}$.
In the uplink configuration, mode $A$ remains at the ground station, while only mode 
$B$ is transmitted through the turbulent atmosphere to the satellite receiver. 
The transmission through the atmosphere can be modeled as an attenuation channel with transmissivity $\tau$, 
which mixes the mode of the quantum state with a thermal mode from the environment.
The thermal mode is described by a Gaussian state with its covariance matrix 
\begin{equation}\label{thermal0}
E_{T}=mI_{2}, \quad m=1+2\tau_{\text{eff}}n.
\end{equation}
Here, $\tau_{\text{eff}}$ represents the effective detection efficiency, and  $n\in \{n_{\text{day}}^{\text{down}},n_{\text{day}}^{\text{up}},n_{\text{night}}^{\text{down}},n_{\text{night}}^{\text{up}}\}$ indicates the mean thermal photon number under different link conditions.

The covariance matrix of the joint state after propagation is denoted by
\begin{equation}
\begin{aligned}\label{sbt0}
\sigma'_{A B T}= & {\left[I_{A} \oplus S_{B, T}\right]\left[\sigma_{A B} \oplus E_{T}\right] } \\
&{\left[I_{A} \oplus S_{B, T}\right]^{\top }. }
\end{aligned}
\end{equation}
The transformation in phase space, as shown in Eq. (\ref{transmit1}) can be expressed by a symplectic operator
\begin{equation}\label{sbt}
S_{B, T}=\begin{pmatrix} \sqrt{\tau}I_{2} &\sqrt{1-\tau}I_{2} \\ -\sqrt{1-\tau}I_{2} & \sqrt{\tau}I_{2} \end{pmatrix}.
\end{equation}

Taking the trace over thermal mode
we obtain the bipartite system for Alice and Bob
\begin{equation}\label{CM2}
\sigma'_{AB} = \begin{pmatrix} \text{cosh}(2s)I_{2} &\sqrt{\tau}\text{sinh}(2s)\sigma_{z} \\ \sqrt{\tau}\text{sinh}(2s)\sigma_{z} & [\tau\text{cosh}(2s)+(1-\tau)m]I_{2} \end{pmatrix}.
\end{equation}
The explicit derivation of the output covariance matrix is given in Appendix \ref{AA}.
Employing Eq. (\ref{st1}),
we obtain an analytic expression of the quantum steerability from Alice to Bob
\begin{equation}\label{ABsteering}
\mathcal{G}^{A \rightarrow B}\left(\sigma'_{A B}\right):=\max \left\{0,\text{ln}\sqrt{\frac{\operatorname{cosh}[2 s]^{2}}{(\tau-m(-1+\tau) \operatorname{cosh}[2 s])^{2}}}\right\},
\end{equation}
while the steerability from Bob to Alice is given by
\begin{equation}\label{BAsteering}
\mathcal{G}^{B \rightarrow A}\left(\sigma'_{A B}\right):=\max \left\{0,\text{ln}\sqrt{\frac{(m(1-\tau)+\tau\operatorname{cosh}[2 s])^{2}}{(\tau-m(-1+\tau) \operatorname{cosh}[2 s])^{2}}}\right\}.
\end{equation}
The analytic derivation of these expressions is provided in Appendix \ref{AB}.
The free space fading channel can be described by a set of pure loss channels $\varepsilon_{\tau}$, represented by $\{P(\tau),\varepsilon_{\tau}\}$, where the loss rate $\tau$ is selected according to the probability distribution $P(\tau)$. Thus, we obtain the average quantum steerability of the quantum state
\cite{2024Satellite}
\begin{equation}\label{slow1}
\mathcal{G}=\int_{0}^{\tau_{\max }} d \tau P(\tau) \mathcal{G}(\tau)\ .
\end{equation}
From Eq. (\ref{ABsteering}) and Eq. (\ref{BAsteering}), it follows that the Gaussian steering depends not only on the squeezing parameter $s$, but also on the thermal photon number and the transmittance of the free space quantum channel. 
The directional asymmetry of quantum steering in flat spacetime is a fundamental feature of continuous-variable quantum information theory
\cite{0Observation,PRL160403,2016Experimental,2025Lorentz,2025Generation,2004Alice,2007Continuous}. 
To assess the degree of quantum steering asymmetry in free space, we define the Gaussian steerability asymmetry as
\begin{equation}
\mathcal{G}_{AB}^{\Delta}\left(\sigma'_{A B}\right) = \vert \mathcal{G}^{B \to A}\left(\sigma'_{A B}\right) - \mathcal{G}^{A \to B}\left(\sigma'_{A B}\right) \vert.
\end{equation}

\begin{figure}[htbp]
\centering
\includegraphics[width=1.03\textwidth]{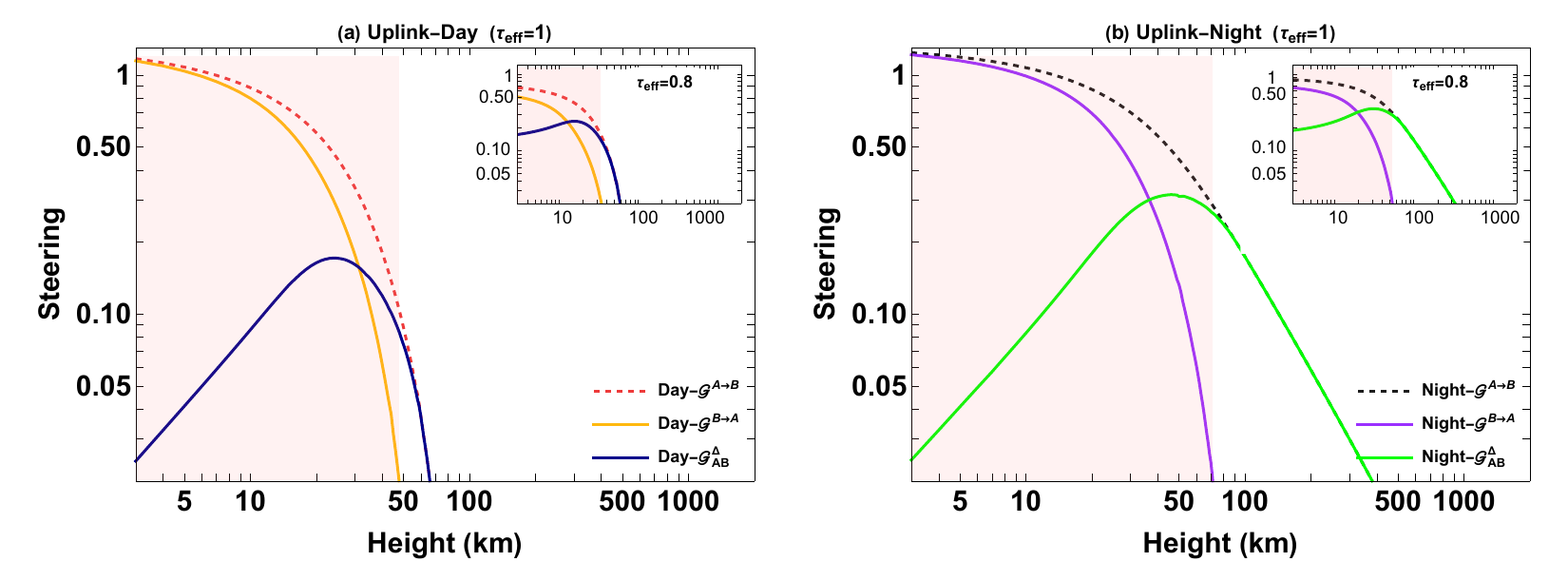}
\includegraphics[width=1.03\textwidth]{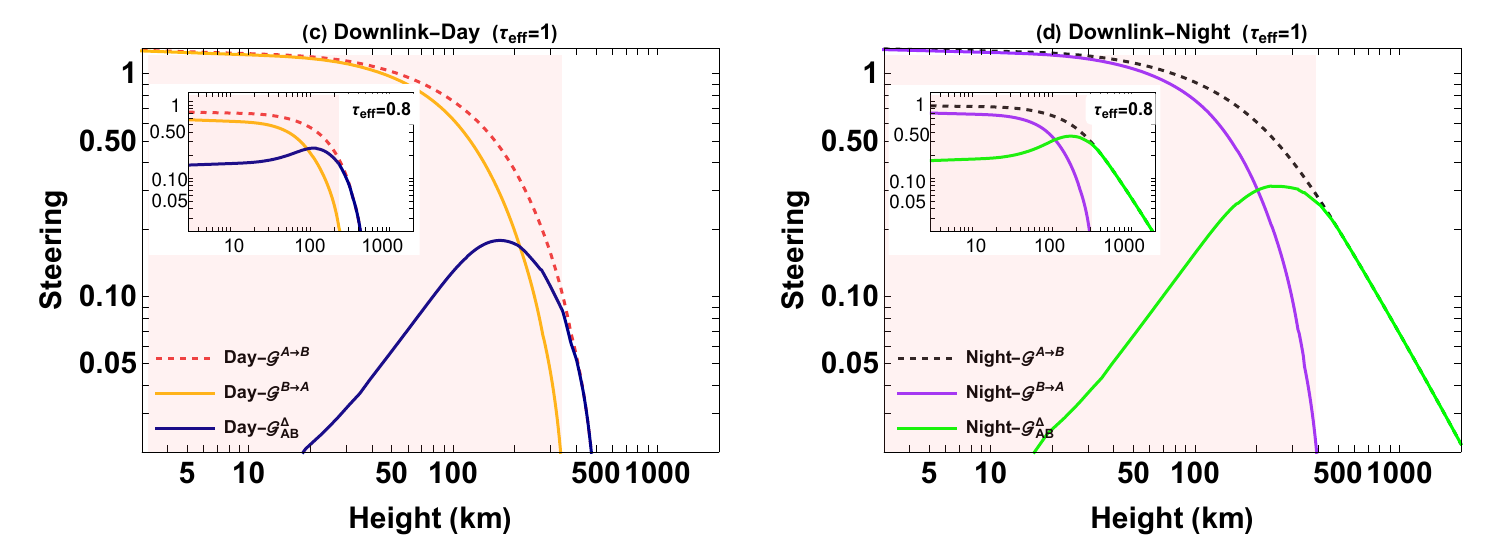}
\caption{ Gaussian quantum steering for uplink and downlink transmissions between a ground station and a satellite. 
The main plot shows an ideal detector with $\tau_{\rm eff}=1$, while the inset illustrates a realistic detector with $\tau_{\rm eff}=0.8$. 
Transmission is modeled using a two-mode squeezed vacuum state propagating through free space, subject to diffraction, atmospheric extinction, turbulence, and receiver-side background photons. 
Parameters are: wavelength $\lambda = 800$ nm, squeezing $s = 1$, beam waist $\omega_0 = 20$ cm, and receiver aperture $a_R = 40$ cm. 
The pale red shaded region marks the regime where two-way Gaussian steering is possible. 
Gaussian non-steerability in the high-loss regime reflects the limitations of Gaussian measurements, rather than a fundamental impossibility of satellite-based continuous variable steering.}
\label{upst}
\end{figure}

\begin{figure}[htbp]
\centering
\includegraphics[width=0.59\textwidth]{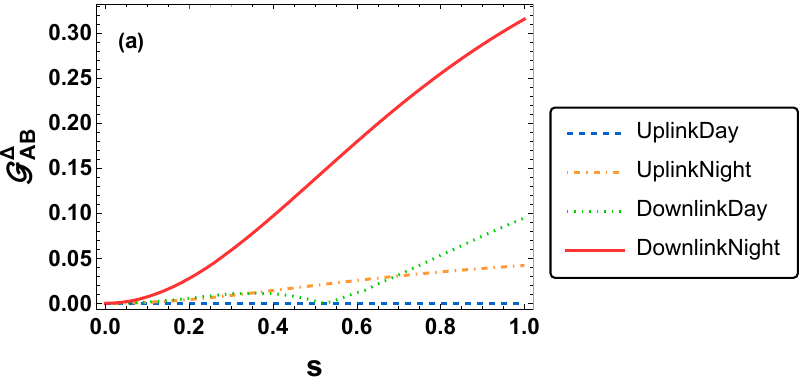}
\includegraphics[width=0.4 \textwidth]{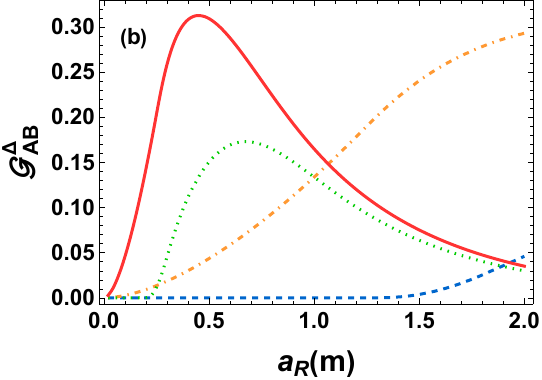}
\caption{ The Gaussian steering asymmetry $\mathcal{G}_{AB}^{\Delta}\left(\sigma'_{A B}\right)$ as functions of  (a) the squeezing parameter and  (b) the receiver aperture.  The satellite altitude is set at $h=300$ km. }
\label{delta}
\end{figure}

In Fig. (\ref{upst}a) - (\ref{upst}d), we present the Gaussian steerabilities
$\mathcal{G}^{A \rightarrow B}\left(\sigma'_{A B}\right)$, $\mathcal{G}^{B \rightarrow A}\left(\sigma'_{A B}\right)$, and the asymmetry $\mathcal{G}_{AB}^{\Delta}\left(\sigma'_{A B}\right)$ as functions of satellite altitude $h$.
The initial resource is a symmetric two-mode squeezed vacuum state, while the atmospheric channel acts on subsystem $B$.
In the uplink configuration [Fig. (\ref{upst}a) and Fig. (\ref{upst}b)], the state is generated at the ground station. Alice retains one mode locally, while Bob’s mode propagates upward through the atmosphere to the satellite. 
The monotonic decrease of steerability with altitude reflects the increasing effective loss and excess noise induced by diffraction, atmospheric attenuation, and turbulence. Under daytime conditions [Fig. (\ref{upst}a)], stronger turbulence and background noise in the atmosphere significantly degrade the transmitted mode, leading to the eventual disappearance of steering. The vanishing of $\mathcal{G}^{B \rightarrow A}$ marks the transition from two-way to one-way steering, while the vanishing of 
$\mathcal{G}^{A \rightarrow B}$ indicates the transition from one-way steering to non-steerability. 

In the downlink configuration [Fig. (\ref{upst}c) and Fig. (\ref{upst}d)], the state is generated at the satellite and mode $B$ propagates downward. Here the channel again acts on subsystem $B$, but the physical ordering of turbulence along the optical path differs. 
From the results of Figs. (\ref{upst}a) and Fig. (\ref{upst}c), we can see that the downlink configuration
consistently achieves higher steerability than the uplink configuration. This discrepancy arises from the different roles of atmospheric turbulence at various stages of the optical path.
In the uplink case, turbulence affects the beam at an early stage when the waist is still narrow, amplifying beam wandering and broadening over the remaining propagation distance. In contrast, in the downlink case, turbulence acts near the terminal stage of propagation, when diffraction has already expanded the beam waist. As a result, turbulence induced wandering has a comparatively reduced impact on the received mode. Furthermore, nighttime operation yields stronger steerability than daytime operation due to reduced thermal background and weaker turbulence.
These results demonstrate that the degradation of Gaussian steering is governed by the combined effect of channel fading and receiver-side noise, and that the observed directional asymmetry is a direct consequence of channel induced imbalance rather than an intrinsic asymmetry of the initial state.

To further examine how the squeezing parameter and receiver configuration influence Gaussian quantum steering, we plot the Gaussian steering asymmetry $\mathcal{G}_{AB}^{\Delta}$ as a function of the receiver aperture $a_{R}$ and the squeezing parameter $s$ in Fig. \ref{delta}. 
The maximum asymmetry occurs at $s=1$, corresponding to the maximally entangled state, highlighting the crucial role of the initial quantum resources. 
For the downlink, the dependence on the receiver aperture is non-monotonic: while increasing $a_R$ initially improves steering by collecting more of the expanded beam, beyond a certain size, the relative impact of receiver-side thermal noise reduces the steering. 
Consequently, an optimal receiver aperture exists for downlink transmission, which we find to be on the order of $a_R \sim 0.4$ m under typical nighttime conditions.

\section{Conclusions} \label{section5}

We have investigated the propagation of the quantum signals in free space channels between ground stations and satellites, incorporating diffraction, atmospheric attenuation, receiver-side background photons, and turbulence into a unified fading and noisy quntum channel. We model the link between transmitter and receiver as an instantaneous lossy channel.
Using a two-mode squeezed vacuum state, we quantified Gaussian steering and its directional asymmetry under both uplink and downlink configurations.

Our analysis shows that quantum steering degrades with increasing orbital altitude, exhibiting transitions from two-way to one-way steering and eventually to non-steerability.
Downlink transmission consistently outperforms uplink because turbulence acts mainly on the expanded beam at the final stage of propagation, while in the uplink turbulence affects the initial propagation, causing stronger beam wandering. 
Moreover, nighttime atmospheric conditions reduce the number of background thermal photons compared to daytime, leading to improved controllability and higher transmission efficiency. 
Nighttime conditions, with fewer background photons, further improve steerability, making nighttime downlink the most favorable regime. These findings highlight the importance of channel asymmetries and receiver-side background photons in free space quantum communication.

A limitation of the present analysis  is the focus on the zenith configuration, which corresponds to the shortest atmospheric path and provides a benchmark scenario for evaluating the combined effects of diffraction, attenuation, turbulence, and detection noise.
For nonzero zenith angles, longer slant paths would generally lead to stronger cumulative channel degradation and lower steerability. Therefore, the results reported here should be understood as baseline predictions for high elevation links. Extending this framework to arbitrary elevation angles remains an important direction for future work.

\begin{acknowledgments}
This work is supported by the National Natural Science Foundation of China under Grants No. 12505084 and No. 12374408, the Natural Science Foundation of Hunan Province under Grant No. 2025JJ60019, and the Liaoning Revitalization Talents Program
(XLYC2503099).
\end{acknowledgments}

\begin{appendix}
\section{Derivation of the Output Covariance Matrix}\label{AA}
In this appendix, we provide the detailed derivation of the covariance matrix of the bipartite
Gaussian state after propagation through the free space fading and noisy quntum channel. This derivation
supplements the results presented in Sec. IV and leads to Eq. (\ref{CM2}) of the main text.

We start from the two-mode squeezed vacuum state with covariance matrix given in Eq. (\ref{CM1}).
The covariance matrix of the initial state is \cite{2007Continuous}
\begin{equation}\label{CM11}
\sigma_{AB} = \begin{pmatrix} \alpha I_{2} &\beta \sigma_{z} \\  \beta\sigma_{z} & \alpha I_{2} \end{pmatrix},
\end{equation}
where $\alpha=\text{cosh}(2s)$, $\beta=\text{sinh}(2s)$,
$I_{2}=\text{diag(1,1)}$, and $\sigma_{z}=\text{diag(1,-1)}$.
Mode B is mixed with a thermal mode of covariance matrix 
$E_{T}=mI_{2}$ through a beamsplitter of transmissivity $\tau$, represented by the symplectic transformation  \cite{2024Satellite}
\begin{equation}
S_{B, T}=\begin{pmatrix} \sqrt{\tau}I_{2} &\sqrt{1-\tau}I_{2} \\ -\sqrt{1-\tau}I_{2} & \sqrt{\tau}I_{2} \end{pmatrix}.
\end{equation}
The covariance matrix of the Gaussian state describing the complete system is given by
\begin{equation}
\begin{aligned}
\sigma'_{A B T}= & {\left[I_{A} \oplus S_{B, T}\right]\left[\sigma_{A B} \oplus E_{T}\right] } \\
&{\left[I_{A} \oplus S_{B, T}\right]^{\top }. }
\end{aligned}
\end{equation}
We derive the covariance matrix form of the complete quantum state
\[
\sigma'_{A B T}=\begin{pmatrix}
I_{2} & 0 & 0 \\
0 & \sqrt{\tau}I_{2} & \sqrt{1-\tau}I_{2} \\
0 & -\sqrt{1-\tau}I_{2} & \sqrt{\tau}I_{2}
\end{pmatrix}
\begin{pmatrix}
 \alpha I_{2} & \beta \sigma_{z} & 0 \\
\beta \sigma_{z} &  \alpha I_{2} & 0 \\
0 & 0 & mI_{2}
\end{pmatrix}\\
\begin{pmatrix}
I_{2} & 0 & 0 \\
0 & \sqrt{\tau}I_{2} & \sqrt{1-\tau}I_{2} \\
0 & -\sqrt{1-\tau}I_{2} & \sqrt{\tau}I_{2}
\end{pmatrix}^\top
=
\]
\[
\begin{pmatrix}
\alpha I_{2} & \sqrt{\tau}\beta \sigma_{z} & (-\sqrt{1-\tau})\beta \sigma_{z} \\
\sqrt{\tau}\beta \sigma_{z} & \bigl[\tau\alpha  + (1-\tau)m\bigr]I_{2} & (m-\alpha )\sqrt{\tau(1-\tau)}I_{2} \\
(-\sqrt{1-\tau})\beta \sigma_{z} & (m-\alpha )\sqrt{\tau(1-\tau)}I_{2} & \bigl[(1-\tau)\alpha  + \tau m\bigr]I_{2}
\end{pmatrix}.
\]
Taking the partial trace over the thermal mode amounts to discarding the rows/columns, thus yielding the reduced bipartite  covariance matrix
\begin{equation}\label{CM21}
\sigma'_{AB} = \begin{pmatrix} \text{cosh}(2s)I_{2} &\sqrt{\tau}\text{sinh}(2s)\sigma_{z} \\ \sqrt{\tau}\text{sinh}(2s)\sigma_{z} & [\tau\text{cosh}(2s)+(1-\tau)m]I_{2} \end{pmatrix}.
\end{equation}

\section{Analytic Expressions for Gaussian Steering}\label{AB}

In this appendix, we provide the explicit calculation of the Gaussian steering measures
used in Sec. IV, leading to the analytic expressions reported in Eqs. (\ref{ABsteering}) and (\ref{BAsteering}).

For the definition of Gaussian quantum steering and covariance matrix $\sigma'_{AB}$, one needs $\operatorname{det} A$, $\operatorname{det} B$, and $\operatorname{det} \sigma'_{A B}$. 
$A$ represents the covariance submatrix for subsystem Alice, and $B$ is the covariance submatrix for subsystem Bob. Using block determinant identities for 2×2 Gaussian states,
a direct calculation yields 
\begin{equation}
\begin{aligned}
     &\operatorname{det} A =(\operatorname{cosh}[2 s])^{2}, \quad\operatorname{det} B =(m(1-\tau)+\tau\operatorname{cosh}[2 s])^{2},\\
     &\operatorname{det} \sigma'_{A B} =(\tau-m(-1+\tau) \operatorname{cosh}[2 s])^{2},
\end{aligned}
\end{equation}
Employing Eq. (\ref{st1}),
we obtain an analytic expression of the quantum steerability from Alice to Bob \cite{2014Quantification}
\begin{align}\label{ABsteering1}
\mathcal{G}^{A \rightarrow B}\left(\sigma'_{A B}\right)
& =\max \left\{0,\text{ln}\sqrt{\frac{\operatorname{cosh}[2 s]^{2}}{(\tau-m(-1+\tau) \operatorname{cosh}[2 s])^{2}}}\right\},
\end{align}
while the steerability from Bob to Alice is given by
\begin{align}\label{BAsteering1}
\mathcal{G}^{B \rightarrow A}\left(\sigma'_{A B}\right)
& =\max \left\{0,\text{ln}\sqrt{\frac{(m(1-\tau)+\tau\operatorname{cosh}[2 s])^{2}}{(\tau-m(-1+\tau) \operatorname{cosh}[2 s])^{2}}}\right\}.
\end{align}
\end{appendix}

\bibliographystyle{unsrt}
\bibliography{ref}

@article{2019Satellite,
  title={Satellite-mediated quantum atmospheric links},
  author={ Vasylyev, D.  and  Vogel, W.  and  Moll, F. },
  journal={Phys. Rev. A},
  volume={99},
  pages={053830},
  year={2019},
}

@article{2016Vasylyev,
  title={Atmospheric Quantum Channels with Weak and Strong Turbulence},
  author={ Vasylyev, D.  and  Semenov, A.  and  Vogel, W. },
  journal={Phys. Rev. Lett.},
  volume={117},
  pages={090501},
  year={2016},
}

@article{2024Phase,
  title={Phase-selective tripartite entanglement and asymmetric Einstein-Podolsky-Rosen steering in squeezed optomechanics},
  author={Jiao, Y. and others},
journal={Phys. Rev. A},
  volume={112},
  pages={012421},
  year={2024},
}

@article{2021Limits,
  title={Limits and Security of Free-Space Quantum Communications},
  author={ Pirandola, S. },
  journal={Phys. Rev. Res.},
  volume={3},
 pages={013279},
  year={2021},
}

@article{wu2025Gaussian,
  title={Gaussian tripartite steering in Schwarzschild black hole},
  author={ Wu, S.M.  and  Wu, H.Y.  and  Wang, Y.X. and  Wang, J. },
  journal={Phys. Lett. B},
  volume={865},
  pages={139493},
  year={2025},
}

@article{2020Satellite,
  title={Satellite Quantum Communications: Fundamental Bounds and Practical Security},
  author={Pirandola, S.},
 journal={Phys. Rev. Res.},
  volume={3},
 pages={023130},
  year={2021},
}

@article{2024Satellite,
  title={Satellite-based entanglement distribution and quantum teleportation with continuous variables},
  author={ Gonzalez-Raya, T.  and  Pirandola, S.  and  Sanz, M. },
  journal={Commun. Phys.},
  volume={7},
  pages={26},
  year={2024},
}

@book{Svelto2010Principles,
  title={Principles of Lasers},
  author={ O. Svelto},
  publisher={Principles of Lasers},
  year={2010},
}

@article{1964Modulation,
  title={Modulation Transfer Function Associated with Image Transmission through Turbulent Media},
  author={ Hufnagel, R. E.  and  Stanley, N. R. },
  journal={J. Opt. Soc. Am.},
  volume={54},
  pages={52},
  year={1964},
}

@article{Valley1980Isoplanatic,
  title={Isoplanatic degradation of tilt correction and short-term imaging systems},
  author={ G. C. Valley },
  journal={Appl. Opt.},
  volume={19},
  pages={574},
  year={1980},
}

@article{Fante1975Electromagnetic,
  title={Electromagnetic beam propagation in turbulent media},
  author={R. L. Fante },
  journal={Proc. IEEE},
  volume={63},
  pages={1669},
  year={1975},
}

@article{Fante1980Electromagnetic,
  title={Electromagnetic beam propagation in turbulent media: An update},
  author={ R. L. Fante},
  journal={Proc. IEEE},
  volume={68},
  pages={1424},
  year={1980},
}

@article{1973Short,
  title={Short-term average optical-beam spread in a turbulent medium},
  author={ Yura, H. T. },
  journal={J. Opt. Soc. Am.},
  volume={63},
  pages={567},
  year={1973},
}

@article{2012Toward,
  title={Toward Global Quantum Communication: Beam Wandering Preserves Nonclassicality},
  author={ Vasylyev, D.  and  Semenov, A.  and  Vogel, W. },
  journal={Phys. Rev. Lett.},
  volume={108},
  pages={220501},
  year={2012},
}

@article{2011Gaussian,
  title={Gaussian quantum information},
  author={ Weedbrook, C.  and  Pirandola, S.  and García-Patrón, R. and  Cerf, N.  and  Ralph, T.  and  Shapiro, J.  and  Lloyd, S. },
  journal={Rev. Mod. Phys.},
  volume={84},
  pages={621},
  year={2011},
}

@article{2007Steering,
  title={Steering, entanglement, nonlocality, and the Einstein-Podolsky-Rosen paradox},
  author={ Wiseman, H. M.  and  Jones, S. J.  and  Doherty, A. C. },
  journal={Phys. Rev. Lett.},
  volume={98},
  pages={140402},
  year={2007},
}

@article{2014Quantification,
  title={Quantification of Gaussian quantum steering},
  author={ Kogias, I.  and  Lee, A. R.  and  Ragy, S.  and  Adesso, G. },
  journal={Phys. Rev. Lett.},
  volume={114},
  pages={060403},
  year={2015},
}

@article{2015Gaussian,
  title={Gaussian quantum steering and its asymmetry in curved spacetime},
  author={ Wang, J.  and  Cao, H.  and  Jing, J.  and  Fan, H.},
  journal={Phys. Rev. D},
  volume={93},
  pages={125011},
  year={2016},
}

@article{2024Gaussian,
  title={Gaussian quantum steering for continuous variables sharing in an expanding universe},
  author={ Wu, H.  and  Gong, X.  and  Liu, T.  and  Wu, S. M. },
  journal={Eur. Phys. J. C},
  volume={84},
   pages={856},
  year={2024},
}

@article{2012Measuring,
  title={Measuring Gaussian quantum information and correlations using the Renyi entropy of order 2},
  author={ Adesso, G.  and  Girolami, D.  and  Serafini, A. },
  journal={Phys. Rev. Lett.},
  volume={109},
  pages={190502},
  year={2012},
}

@article{2007Continuous,
  title={Continuous-variable entanglement sharing in noninertial frames},
  author={ Adesso, G.  and  Fuentes-Schuller, I.  and  Ericsson, M. },
  journal={Phys. Rev. A},
volume={76},
  pages={062112},
  year={2007},
}

@article{0Observation,
  title={Observation of one-way Einstein-Podolsky-Rosen steering},
  author={Händchen, V.  and  Eberle, T.  and  Steinlechner, S.  and  Samblowski, A.  and  Franz, T.  and  Werner, R. F.  and  Schnabel, R. },
  journal={Nat. Photonics},
volume={6},
  pages={596},
  year={2012},
}

@article{2016Quantum2,
  title={Quantum teleportation with independent sources and prior entanglement distribution over a network},
  author={ Sun, Q. C.  and others},
  journal={Nat. Photon.},
volume={10},
  pages={671},
  year={2016},
}

@article{05Background,
  title={Background noise of satellite-to-ground quantum key distribution},
  author={ E.-L., Miao  and  Z.-F., Han  and  S.-S., Gong  and  T., Zhang  and  D.-S., Diao  and  G.-C., Guo },
  journal={New J. Phy.},
  volume={7},
  pages={215},
  year={2005},
}

@article{09Feasibility,
  title={Feasibility of satellite quantum key distribution},
  author={ Bonato, C.  and  Tomaello, A.  and  Deppo, V. Da  and  Naletto, G. and  Villoresi, P. },
  journal={New J. Phys.},
  volume={11},
  pages={045017},
  year={2009},
}

@article{2025Lorentz,
  title={Lorentz violation alleviates gravitationally induced entanglement degradation},
  author={ Liu, W.  and  Wen, C.  and  Wang, J. },
  journal={J. High Energy Phys.},
  volume={01},
  number={184},
  year={2025},
}

@article{2023Continuous3,
  title={Continuous-variable measurement-device-independent quantum key distribution in free-space channels},
  author={ Ghalaii, M.  and  Pirandola, S. },
  journal={Phys. Rev. A},
  volume={108},
  number={042621},
  year={2023},
}

@article{2025Generation,
  title={Generation of quantum entanglement in superposed diamond spacetime},
  author={ Liu, X.  and  Zeng, C.  and  Wang, J. },
  journal={Eur. Phys. J. C},
  volume={85},
  number={539},
  year={2025},
}

@article{2022Quantum2,
  title={Quantum State Transfer over 1200 km Assisted by Prior Distributed Entanglement},
  author={ Li, B.  and others},
  journal={Phys. Rev. Lett.},
  volume={128},
  pages={170501},
  year={2022},
}

@article{2017Satellite2,
  title={Satellite-based entanglement distribution over 1200 kilometers},
author={ Yin, J.  and others },
  journal={Science},
  volume={356},
  pages={1140},
  year={2017},
}

@article{2017Manipulating,
  title={Manipulating the direction of Einstein-Podolsky-Rosen steering},
  author={ Qin, Z.  and  Deng, X.  and  Tian, C.  and  Wang, M.  and  Su, X.  and  Xie, C.  and  Peng, K. },
  journal={Phys. Rev. A},
  volume={95},
  pages={052114},
  year={2017},
}

@article{PhysRev.47.777,
  title = {Can Quantum-Mechanical Description of Physical Reality Be Considered Complete?},
  author = {Einstein, A. and Podolsky, B. and Rosen, N.},
  journal = {Phys. Rev.},
  volume = {47},
  pages = {777},
  year = {1935},
}

@article{PhysRevLett.119.160501,
  title = {Controlled Asymmetry of Einstein-Podolsky-Rosen Steering with an Injected Nondegenerate Optical Parametric Oscillator},
  author = {Olsen, M. K.},
  journal = {Phys. Rev. Lett.},
  volume = {119},
  pages = {160501},
  year = {2017},
}

@article{Huang:2025gme,
    title = {Can boundary configuration be tuned to optimize directional quantum steering harvesting?},
author = {Huang, X. and Jiang, X. and Wang, Y. and Liu, S. and Wang, Z. and Wu, S.},
    journal ={JHEP},
    volume = {09},
    pages = {023},
    year = {2025},
}

@article{bao1,
  title={Entanglement dynamics in $\kappa$ deformed spacetime},
  author={ Liu, X.  and  Tian, Z.  and  Jing, J. },
  journal={Sci. China Phys. Mech. Astron.},
  volume={67},
  pages={1},
  year={2024},
}

@article{random,
  title={Maximal randomness generation from steering inequality violations using qudits},
  author={ P. Skrzypczyk and D. Cavalcanti},
journal={ Phys. Rev. Lett.}, 
  volume={120},
  pages={260401},
  year={2018},}

@article{2022Gravity,
  title={Gravity-enhanced quantum spatial target detection},
  author={ Liu, Q.  and  Wen, C. and Tian, Z. and Jing, J. and  Wang, J.},
  journal={Phys. Rev. A},
  volume={105},
  pages={062428},
  year={2022},
}

@article{PRL170405,
  title = {Network Quantum Steering},
  author = {Jones, B. D. and \ifmmode \check{S}\else \v{S}\fi{}upi\ifmmode \acute{c}\else \'{c}\fi{}, I. and Uola, R. and other},
  journal = {Phys. Rev. Lett.},
  volume = {127},
  pages = {170405},
  year = {2021},
}

@article{PRL160403,
  title = {Observation of Genuine One-Way Einstein-Podolsky-Rosen Steering},
  author = {Wollmann, S. and Walk, N. and Bennet, A. J. and Wiseman, H. M. and Pryde, G. J.},
  journal = {Phys. Rev. Lett.},
  volume = {116},
  pages = {160403},
  year = {2016},
}

@article{2016Experimental,
  title={Experimental Quantification of Asymmetric Einstein-Podolsky-Rosen Steering},
  author={ Sun, K.  and others},
  journal={Phys. Rev. Lett.},
  volume={116},
  pages={160404},
  year={2016},
}

@article{2004Alice,
  title={Alice falls into a black hole: Entanglement in non-inertial frames},
  author={ Fuentes-Schuller, I.  and  Mann, R. B. },
  journal={Phys. Rev. Lett.},
  volume={95},
  pages={120404},
  year={2004},
}

@article{2004Minimum,
  title={Minimum output entropy of bosonic channels: A conjecture},
  author={ Giovannetti, V.  and  Guha, S.  and  Lloyd, S.  and  Maccone, L.  and  Shapiro, J. H. },
  journal={Phys. Rev. A},
  volume={70},
  pages={032315},
  year={2004},
}

@article{2007Entanglement,
  title={Entanglement in continuous variable systems: Recent advances and current perspectives},
  author={ Adesso, G.  and  Illuminati, F. },
  journal={J Phys. A},
  volume={40},
  pages={7821},
  year={2007},
}

@article{2014Quantum,
  title={Quantum estimation of the Schwarzschild space-time parameters of the Earth},
  author={ Bruschi, D. E.  and  Datta, A.  and  Ursin, R.  and  Ralph, T. C.  and  Fuentes, I. },
  journal={Physical Review D},
  volume={90},
  pages={124001},
  year={2014},
}
\end{document}